\newif\ifrevtex
\IfFileExists{revtex4-2.cls}{\revtextrue}{\revtexfalse}
\ifrevtex
 \documentclass[aps,prl,reprint,superscriptaddress,nofootinbib,longbibliography]{revtex4-2}
 \usepackage{amsmath,amssymb}
\else
 \documentclass[10pt,twocolumn,letterpaper]{article}
 \usepackage[letterpaper,textwidth=178mm,textheight=238mm,columnsep=6mm,top=20mm]{geometry}
 \usepackage{amsmath,amssymb}
 \usepackage{titlesec}
 \renewcommand\thesection{\Roman{section}}
 \titleformat{\section}{\normalfont\small\bfseries\centering}{\thesection.}{0.5em}{\MakeUppercase}
 \titlespacing*{\section}{0pt}{2.2ex plus .5ex}{1.2ex}
 \newenvironment{acknowledgments}{\section*{\normalfont\small\bfseries ACKNOWLEDGMENTS}}{}
 \makeatletter
 \renewcommand\@biblabel[1]{[#1]}
 \makeatother
\fi
\usepackage[T1]{fontenc}
\usepackage{lmodern}
\usepackage{bm}
\usepackage{booktabs}
\usepackage{tikz}
\usepackage{adjustbox}
\usepackage{xcolor}
\usepackage[colorlinks=true,linkcolor=blue!60!black,citecolor=blue!60!black,urlcolor=blue!60!black]{hyperref}

\usetikzlibrary{arrows.meta,calc}
\definecolor{legc}{RGB}{31,90,166}
\definecolor{barc}{RGB}{196,78,38}
\definecolor{facec}{RGB}{236,232,220}
\tikzset{
 vext/.style={circle,draw=black,fill=white,inner sep=1.6pt,line width=0.6pt},
 vint/.style={circle,draw=black,fill=black,inner sep=1.9pt},
 leg/.style={legc,line width=1.3pt},
 bar/.style={barc,line width=1.3pt},
 fspin/.style={font=\small,text=black!75},
 lab/.style={font=\footnotesize},
}

\newcommand{\Id}{I_\Delta}
\newcommand{\Iq}{\mathcal{I}_q}
\newcommand{\bs}[1]{\boldsymbol{#1}}
\newcommand{\ba}{\bs{\alpha}}
\newcommand{\bb}{\bs{\beta}}
\newcommand{\bet}{\bs{\eta}}
\newcommand{\bth}{\bs{\theta}}
\newcommand{\bsig}{\bs{\sigma}}
\newcommand{\wb}{\overline{w}}
\newcommand{\gb}{\overline{\gamma}}
\newcommand{\ang}[1]{\langle #1\rangle}
\newcommand{\M}{\mathbf{M}}
\newcommand{\D}{\mathbf{D}}
\newcommand{\one}{\mathbf{1}}
\newcommand{\Z}{\mathbb{Z}}
\newcommand{\T}{\mathbb{T}}
\newcommand{\sq}{\mathsf{q}}
\newcommand{\sP}{\mathsf{p}}
\newcommand{\St}{\widetilde{S}}

\newcommand{\affA}{Department of Physics, Bo\u{g}azi\c{c}i University, 34342 Bebek, Istanbul, T\"urkiye}
\newcommand{\affB}{Center for Mathematics and its Applications, Khazar University, Mehseti St.\ 41, AZ1096, Baku, Azerbaijan}
\newcommand{\affC}{Instituut voor Theoretische Fysica, K.U.\ Leuven, Celestijnenlaan 200D, B-3001 Leuven, Belgium}
\newcommand{\affD}{Department of Mathematics, Bo\u{g}azi\c{c}i University, 34342 Bebek, Istanbul, T\"urkiye}
\newcommand{\paperabstract}{The tetrahedron index enters both the gauge/YBE correspondence and the 3D index of ideal triangulations. We use it to construct two integrable structures. Fourier expanding a $U(1)\times\Z$ star-triangle relation in the continuous spin, we obtain a star-star relation with integer spins, and from it a Bailey lemma, a vertex Yang-Baxter equation and a twisted Yang-Baxter equation of IRF type. Kashaev's factorization in the Heisenberg double gives an octahedral crossing kernel of four tetrahedron indices, which satisfies the Yang-Baxter equation and is unitary at zero angles. After a geometric collapse, its braid closures agree to all orders with the 3D index for every collapse of the figure-eight knot and for one collapse each of $6_2$ and $6_3$.}

\hypersetup{pdftitle={From the tetrahedron index to integer-spin lattice models and octahedral braid closures},pdfauthor={Ilmar Gahramanov, Sinan Ula\c{s} \"Ozt\"urk, Yaren Y\i ld\i r\i m}}
\begin{document}
\raggedbottom

\ifrevtex
 \title{From the tetrahedron index to integer-spin lattice models\\ and octahedral braid closures}
 \author{Ilmar Gahramanov}
 \email{ilmar.gahramanov@bogazici.edu.tr}
 \affiliation{\affA}
 \affiliation{\affB}
 \author{Sinan Ula\c{s} \"Ozt\"urk}
 \affiliation{\affC}
 \author{Yaren Y\i ld\i r\i m}
 \affiliation{\affA}
 \affiliation{\affD}
 \begin{abstract}
 \paperabstract
 \end{abstract}
 \maketitle
\else
 \twocolumn[{%
 \begin{center}
 {\large\bfseries From the tetrahedron index to integer-spin lattice models\\ and octahedral braid closures\par}
 \vspace{3mm}
 {\small Ilmar Gahramanov$^{1,2}$, Sinan Ula\c{s} \"Ozt\"urk$^{3}$ and Yaren Y\i ld\i r\i m$^{1,4}$\par}
 \vspace{1.5mm}
 {\footnotesize\itshape $^1$\affA\\ $^2$\affB\\ $^3$\affC\\ $^4$\affD\par}
 \vspace{1mm}
 {\footnotesize E-mail: \href{mailto:ilmar.gahramanov@bogazici.edu.tr}{ilmar.gahramanov@bogazici.edu.tr}\par}
 \vspace{3mm}
 \begin{minipage}{0.8\textwidth}\small\paperabstract\end{minipage}
 \end{center}
 \vspace{5mm}}]
\fi

\section{Introduction}

In recent years, there has been significant progress in understanding the relation between supersymmetric gauge theories and exactly solvable lattice models of statistical mechanics, known as the gauge/YBE correspondence \cite{Spiridonov:2010em,Bazhanov:2010kz,Yamazaki:2012cp,Yagi:2015lha,Gahramanov:2017ysd,Gahramanov:2022qge,Mullahasanoglu:2025ont}, see also \cite{Kels:2015bda,Gahramanov:2016ilb,Bozkurt:2020gyy,Catak:2021coz,Mullahasanoglu:2023nes,Catak:2024ygo,Gahramanov:2026iqe}. Due to this correspondence, equalities of partition functions of dual theories give local identities for Boltzmann weights, such as the star-triangle and star-star relations. In a parallel development, Dimofte, Gaiotto and Gukov assigned to each ideal tetrahedron the theory of a free chiral multiplet and its superconformal index, the tetrahedron index \cite{Dimofte:2011py,Dimofte:2011ju}. It is the building block of the 3D index of an ideal triangulation \cite{Dimofte:2011py,Garoufalidis:2012ix}, which for suitable triangulations is a topological invariant of cusped hyperbolic 3-manifolds \cite{Garoufalidis:2016ghhr}.

In this paper, we use this function to construct two integrable structures. The first one is a lattice model with integer spins. We start from the $U(1)\times\Z$ star-triangle relation of \cite{Gahramanov:2016wxi}, whose Boltzmann weights depend on a continuous and a discrete spin. Fourier expanding in the continuous spin, we obtain a star-star relation in which all spins are integers and every weight is a convolution of two tetrahedron indices. The second structure is an octahedral crossing kernel, obtained from the pentagon identity by Kashaev's factorization of the $R$-matrix in the Heisenberg double \cite{Kashaev:1995heis,Kashaev:1998qt}. It carries one octahedron of four tetrahedra at each crossing.

The integer-spin star-star relation \eqref{eq:SSR} can be written as a Bailey lemma. Using the parameter-permutation method of \cite{Derkachov:2012iv}, we obtain from it a vertex Yang-Baxter equation, and using Baxter's four-leg move \cite{Baxter:1997tn}, a twisted Yang-Baxter equation of IRF type. Both hold as identities of absolutely convergent kernels. The same chain was carried out in \cite{Gahramanov:2015cva} for an $SU(2)$ index with continuous and discrete spins, and our model is its $U(1)$ counterpart in integer spins. On the topological side, the octahedral crossing kernel \eqref{eq:Roct} satisfies the Yang-Baxter equation as an identity of bounded operators. Its braid closures diverge, but after a geometric collapse of the octahedral decomposition \cite{Garoufalidis:2024yoon}, they agree with the 3D index to all orders for all four admissible segments of $4_1$ and for one segment each of $6_2$ and $6_3$.

The quantum dilogarithm on the self-dual group $\T\times\Z$ was introduced in \cite{Woronowicz:2000}. Garoufalidis and Kashaev observed that its Fourier coefficients are, up to normalization, the tetrahedron indices, and used it in a state integral on ideal triangulations whose Laurent coefficients are the 3D index \cite{Garoufalidis:2017xah}. The 3D index itself was recently obtained from a $\Z\times\Z$ edge-type state integral \cite{Saccardo:2026tqft}. Kashaev constructed an operator solution of the Yang-Baxter equation and a gauge-invariant lattice model of IRF type from a quantum dilogarithm over any self-dual locally compact abelian group \cite{Kashaev:2015nya}. Such dilogarithms, including the one on $\T\times\Z$, were used to construct three-dimensional integrable lattice models \cite{Bazhanov:2025fyo}. An integrable model with integer spins and a dual formulation on the circle was found in \cite{Bazhanov:2023uyl}. Our constructions differ from these in two respects: the integer-spin weights arise from a supersymmetric duality via the gauge/YBE correspondence, and the crossing kernel is evaluated on braid closures, meeting the approach of \cite{Garoufalidis:2017xah} only after the collapse.

The rest of this paper is organized as follows. After recalling the tetrahedron index, we present the integer-spin star-star relation, the Bailey lemma and two Yang-Baxter equations. Then we construct the octahedral crossing kernel and study its braid closures and partial traces. We conclude with a few open problems.

\section{Tetrahedron index and the pentagon identity}\label{sec:tet}

In this section, we collect the properties of the tetrahedron index that we use below. Throughout the paper we assume $0<q<1$. The tetrahedron index is defined by the following series \cite{Dimofte:2011py}:
\begin{equation}\label{eq:Idef}
\Id(m,e)=\sum_{n=(|e|-e)/2}^{\infty}\frac{(-1)^n q^{\frac12 n(n+1)-(n+\frac12 e)m}}{(q)_n\,(q)_{n+e}},
\end{equation}
where $m,e\in\Z$ and $(q)_n=(q;q)_n$.\footnote{Physically, $\Id(m,e)$ is the index of a free chiral multiplet with magnetic flux $m$ and electric charge $e$ with respect to the $U(1)$ flavour symmetry.} Summing over the electric charge with a fugacity $z$, one obtains \cite{Dimofte:2011py,Gahramanov:2013rda}
\begin{equation}\label{eq:Iq}
\Iq[m,z]:=\sum_{e\in\Z}\Id(m,e)\,z^e=\frac{(q^{1-\frac m2}z^{-1};q)_\infty}{(q^{-\frac m2}z;q)_\infty}.
\end{equation}
The Laurent domain of this function is $0<|z|<q^{-|m|/2}$. We shall frequently use the relations
\begin{equation}\label{eq:Iqrel}
\begin{gathered}
\Iq[m,z]\,\Iq[m,q/z]=1,\\
\Iq[-m,z]=\big(-q^{-\frac12}z\big)^m\,\Iq[m,z],
\end{gathered}
\end{equation}
and the triality relations of Dimofte, Gaiotto and Gukov,\footnote{Geometrically, triality reflects the cyclic symmetry of the three pairs of opposite edges of a tetrahedron.}
\begin{equation}\label{eq:triality}
\begin{split}\Id(m,e)&=\big(-q^{\frac12}\big)^{-e}\Id(e,-e-m)\\&=\big(-q^{\frac12}\big)^{m}\Id(-e-m,m).\end{split}
\end{equation}
The relations \eqref{eq:Iqrel} follow directly from the product form \eqref{eq:Iq}.

The most important property of the tetrahedron index is the pentagon identity \cite{Dimofte:2011py}
\begin{multline}\label{eq:pentagon}
\Id(m_1-e_2,e_1)\,\Id(m_2-e_1,e_2)\\=\sum_{e_3\in\Z}q^{e_3}\,\Id(m_1,e_1+e_3)\\
\times\Id(m_2,e_2+e_3)\,\Id(m_1+m_2,e_3).
\end{multline}
It has two interpretations. Physically, it expresses the duality between $\mathcal N=2$ SQED with one flavour and the XYZ model \cite{Dimofte:2011py,Gahramanov:2013rda,Gahramanov:2014ona}. Geometrically, the left-hand side represents two tetrahedra glued along a face and the right-hand side three tetrahedra around a common edge. The identity is the invariance of the index under the $2$-$3$ Pachner move, and the sum over $e_3$ is the sum over the charge of the new edge. The weight $q^{e_3}$ of this edge will reappear as the edge measure in the braid closures below. For our later purposes we will also need the following form of \eqref{eq:pentagon}, which follows by triality:
\begin{multline}\label{eq:fiveterm}
\Id(m,a)\,\Id(-e-a,b)=\sum_{d\in\Z}\big(-q^{-\frac12}\big)^d\,\Id(-e,b-d)\\
\times\Id(m-e+b-d,d)\,\Id(m+b,a-d).
\end{multline}

\section{An integer-spin star-star relation}\label{sec:SSR}

The spectral parameters of our model are pairs $\ba=(\alpha,\mu)$ with $\alpha$ real and $\mu\in\Z$. We put
\begin{equation}
\eta=\tfrac12,\qquad \bet=(\eta,0),\qquad \ang{\ba}=\alpha\mu .
\end{equation}
For $n,d\in\Z$ we introduce the Boltzmann weight
\begin{equation}\label{eq:w}
\begin{split}w_{\ba}(n,d)=(-1)^d\sum_{e\in\Z}&q^{\alpha(2e+d-n)}\,\Id(d+\mu,e)\\&\times\Id(\mu-d,e+d-n),\end{split}
\end{equation}
and $\wb_{\ba}=w_{\bet-\ba}$. Thus $w_{\ba}$ is a convolution of two tetrahedron indices. For $\alpha>0$ the sum converges absolutely, and by \eqref{eq:Iq} the generating function in the first argument has a product form,
\begin{equation}\label{eq:wGF}
\sum_{n\in\Z}w_{\ba}(n,d)\,z^n=(-z)^d\,\Iq\big[d+\mu,q^{\alpha}z\big]\,\Iq\big[\mu-d,q^{\alpha}/z\big].
\end{equation}
We will also need the normalization factor
\begin{equation}\label{eq:gamma}
\gamma_{\ba}=q^{2\alpha\mu}\frac{(q^{1-\mu-2\alpha};q)_\infty}{(q^{2\alpha-\mu};q)_\infty},\qquad \gb_{\ba}=\gamma_{\bet-\ba}.
\end{equation}

The main result of this section is the following identity. Let $\ba_1+\ba_2+\ba_3=\bet$ with $0<\alpha_i<\eta$. Then for $m_i,n_i\in\Z$ with $n_1+n_2+n_3=0$ one has
\begin{multline}\label{eq:SSR}
\sum_{m_0\in\Z}w_{\ba_1}(n_1,m_1-m_0)\,w_{\ba_2}(n_2,m_2-m_0)\\
\times w_{\ba_3}(n_3,m_3-m_0)\\
=\gamma_{\ba_1}\gamma_{\ba_2}\gamma_{\ba_3}\sum_{t\in\Z}\wb_{\ba_3}(t,m_1-m_2)\\
\times\wb_{\ba_2}(n_1-t,m_1-m_3)\\
\times\wb_{\ba_1}(n_2+t,m_2-m_3).
\end{multline}
\paragraph{Gauge theory origin.}
The point of departure for \eqref{eq:SSR} is the equality of the superconformal indices of a pair of three-dimensional $\mathcal N=2$ dual theories \cite{Gahramanov:2013rda,Gahramanov:2014ona,Gahramanov:2016wxi}:
\begin{itemize}
\item Theory A: $U(1)$ gauge theory with six chiral multiplets;
\item Theory B: nine chiral multiplets, i.e.\ the mesons of theory A.
\end{itemize}
For $\prod_i\xi_i=\prod_i\zeta_i=q^{1/2}$ and $\sum_iM_i=-\sum_iN_i=k$ the equality of indices reads
\begin{multline}\label{eq:sumint}
\sum_{m\in\Z}\oint\frac{dz}{2\pi iz}(-z)^{-3m-k}\\
\times\prod_{i=1}^3\Iq[m+M_i,\xi_i/z]\,\Iq[N_i-m,\zeta_iz]\\
=\prod_{i=1}^3\xi_i^{M_i}\zeta_i^{N_i}\prod_{i,j=1}^3\Iq[M_i+N_j,\xi_i\zeta_j],
\end{multline}
where the sum and the integral run over the magnetic flux and the holonomy of the $U(1)$ gauge field.\footnote{The constraints on the fugacities and fluxes have a physical origin. Theory A has the monopole superpotential $\mathcal W=\mathfrak M^++\mathfrak M^-$, which breaks the axial and the topological $U(1)$ symmetries \cite{Benini:2017dud} and thus imposes $\prod_i\xi_i\zeta_i=q$ and $\sum_i(M_i+N_i)=0$. Splitting the first condition as $\prod_i\xi_i=\prod_i\zeta_i=q^{1/2}$ only fixes the origin of $z$.} It was observed in \cite{Gahramanov:2016wxi} that \eqref{eq:sumint} is a star-triangle relation for spins $\sigma=(x,m)\in U(1)\times\Z$ with the Boltzmann weight
\begin{multline}
W_{\ba}(\sigma,\sigma')=\Big(-\frac{x}{x'}\Big)^{m-m'}\Iq\Big[m-m'+\mu,\,q^{\alpha}\frac{x}{x'}\Big]\\
\times\Iq\Big[m'-m+\mu,\,q^{\alpha}\frac{x'}{x}\Big].
\end{multline}
By \eqref{eq:wGF}, our weight is the Fourier coefficient of $W_{\ba}$ in the continuous spin,
\begin{equation}\label{eq:Wfourier}
W_{\ba}(\sigma,\sigma')=\sum_{n\in\Z}w_{\ba}(n,m-m')\Big(\frac{x}{x'}\Big)^n .
\end{equation}
When \eqref{eq:Wfourier} is inserted into the star-triangle relation, the integral over the continuous spin of the central vertex gives the conservation law $n_1+n_2+n_3=0$. On the triangle side the three edge modes are fixed by the external modes up to one free integer $t$. This gives \eqref{eq:SSR}.\footnote{We have also checked \eqref{eq:SSR} as an exact $q$-series, both for vanishing and for non-vanishing discrete parameters $\mu_i$.}

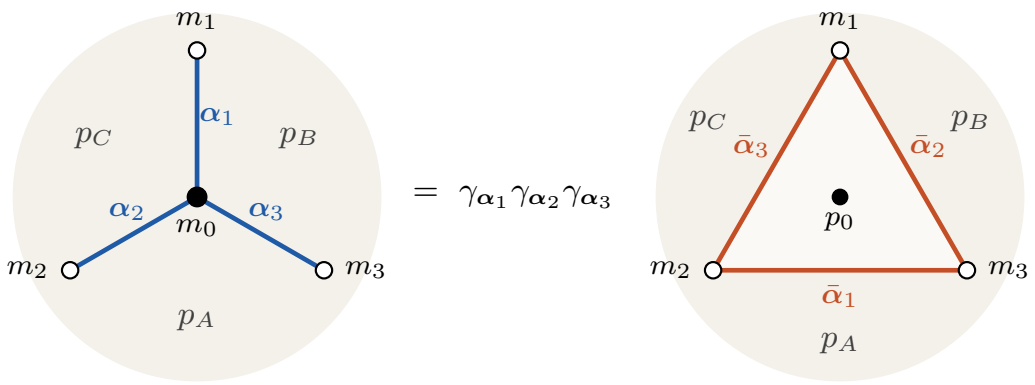
\begin{figure}[t]
\centering
\begin{adjustbox}{max width=0.8\columnwidth}
\begin{tikzpicture}[scale=0.92]
\begin{scope}
 \fill[facec!60] (0,0) circle (1.95);
 \coordinate (O) at (0,0);
 \coordinate (A) at (90:1.55); \coordinate (B) at (210:1.55); \coordinate (C) at (330:1.55);
 \draw[leg] (O)--(A) (O)--(B) (O)--(C);
 \node[vint] at (O) {};
 \foreach \p/\t/\pos in {A/m_1/above,B/m_2/left,C/m_3/right} \node[vext,label={[lab]\pos:$\t$}] at (\p) {};
 \node[lab,below=3pt] at (O) {$m_0$};
 \node[legc,lab] at ($(O)!0.55!(A)+(0.22,0)$) {$\ba_1$};
 \node[legc,lab] at ($(O)!0.55!(B)+(0,0.27)$) {$\ba_2$};
 \node[legc,lab] at ($(O)!0.55!(C)+(0,0.27)$) {$\ba_3$};
 \node[fspin] at (150:1.25) {$p_C$}; \node[fspin] at (30:1.25) {$p_B$}; \node[fspin] at (270:1.3) {$p_A$};
\end{scope}
\node at (3.35,0) {$=\ \gamma_{\ba_1}\gamma_{\ba_2}\gamma_{\ba_3}$};
\begin{scope}[xshift=6.8cm]
 \fill[facec!60] (0,0) circle (1.95);
 \coordinate (A) at (90:1.55); \coordinate (B) at (210:1.55); \coordinate (C) at (330:1.55);
 \fill[facec!25] (A)--(B)--(C)--cycle;
 \draw[bar] (A)--(B)--(C)--cycle;
 \foreach \p/\t/\pos in {A/m_1/above,B/m_2/left,C/m_3/right} \node[vext,label={[lab]\pos:$\t$}] at (\p) {};
 \node[vint,inner sep=1.5pt] at (0,0) {}; \node[lab,below=1pt] at (0,0) {$p_0$};
 \node[barc,lab] at (150:1.08) {$\bar{\ba}_3$};
 \node[barc,lab] at (30:1.08) {$\bar{\ba}_2$};
 \node[barc,lab] at (270:1.05) {$\bar{\ba}_1$};
 \node[fspin] at (150:1.6) {$p_C$}; \node[fspin] at (30:1.6) {$p_B$}; \node[fspin] at (270:1.55) {$p_A$};
\end{scope}
\end{tikzpicture}
\end{adjustbox}
\caption{The star-star relation \eqref{eq:SSR} in vertex-face form, with $\bar\ba_i=\bet-\ba_i$. Each weight sits on an edge between two vertex spins $m$ and depends on the difference of the face spins $p$ on its two sides. Filled dots are summed: the vertex spin $m_0$ on the left and the face spin $p_0$ on the right. Edges carrying $w$ are blue, edges carrying $\wb$ are red.}
\label{fig:SSR}
\end{figure}

The relation \eqref{eq:SSR} has a simple geometric meaning. Write $n_1=p_B-p_C$, $n_2=p_C-p_A$, $n_3=p_A-p_B$ and $t=p_0-p_C$ with integer face spins $p$. Then the first argument of each weight is a difference of face spins and the second a difference of vertex spins. The left-hand side becomes a sum over a vertex spin $m_0$, and the right-hand side a sum over a face spin $p_0$, see Figure~\ref{fig:SSR}. Thus \eqref{eq:SSR} is a three-leg star-star relation of IRF type in the sense of Baxter \cite{Baxter:1997tn}.

The weights satisfy the reflection symmetry $w_{\ba}(n,d)=w_{\ba}(-n,-d)$ and $w_{\bet}(n,d)=\delta_{n,0}$. Moreover, for $0<\alpha<\eta$ one has the inversion relations
\begin{equation}\label{eq:inv}
\sum_{j\in\Z}\wb_{\ba}(j,d)\,\wb_{-\ba}(J-j,d)=q^{-2\ang{\ba}}\delta_{J,0},\qquad \gamma_{\ba}\gb_{\ba}=1.
\end{equation}
These properties follow from \eqref{eq:Iqrel} alone.

\begin{figure}[t]
\centering
\begin{adjustbox}{max width=0.8\columnwidth}
\begin{tikzpicture}[x=1cm,y=1cm,line join=round]
\newcommand{\bipy}{%
 \coordinate (T) at (0,1.6); \coordinate (B) at (0,-1.6);
 \coordinate (P1) at (-1.35,0.15); \coordinate (P2) at (1.35,0.25); \coordinate (P3) at (0.25,-0.45);}
\begin{scope}
 \bipy
 \fill[legc!7] (T)--(P1)--(P3)--cycle; \fill[legc!13] (T)--(P3)--(P2)--cycle;
 \fill[legc!4] (B)--(P1)--(P3)--cycle; \fill[legc!10] (B)--(P3)--(P2)--cycle;
 \fill[barc!25] (P1)--(P2)--(P3)--cycle;
 \draw[black!45,densely dashed,line width=0.6pt] (P1)--(P2);
 \draw[line width=0.9pt] (T)--(P1) (T)--(P2) (T)--(P3) (B)--(P1) (B)--(P2) (B)--(P3) (P1)--(P3)--(P2);
 \node[lab,barc,anchor=west] (gf) at (1.25,-0.9) {glued face};
 \draw[barc,-{Stealth[length=1.6mm]}] (gf.west)--(0.45,-0.12);
 \node[lab,legc,anchor=east] at (-0.6,1.05) {$\Id(d{+}\mu{-}e_2,e_1)$};
 \node[lab,legc,anchor=east] at (-0.6,-1.05) {$\Id(\mu{-}d{-}e_1,e_2)$};
 \node[lab] at (0,-2.15) {two tetrahedra};
\end{scope}
\node at (2.85,0) {$\longleftrightarrow$};
\node[lab] at (2.85,0.4) {$2$-$3$};
\begin{scope}[xshift=5.0cm]
 \bipy
 \fill[legc!7] (T)--(P1)--(P3)--cycle; \fill[legc!13] (T)--(P3)--(P2)--cycle;
 \fill[legc!4] (B)--(P1)--(P3)--cycle; \fill[legc!10] (B)--(P3)--(P2)--cycle;
 \draw[black!45,densely dashed,line width=0.6pt] (P1)--(P2);
 \draw[legc,line width=1.4pt] (T)--(B);
 \draw[line width=0.9pt] (T)--(P1) (T)--(P2) (T)--(P3) (B)--(P1) (B)--(P2) (B)--(P3) (P1)--(P3)--(P2);
 \node[legc,lab,left] at (-0.02,0.85) {$e_3$};
 \node[lab] at (0,-2.15) {three tetrahedra};
\end{scope}
\end{tikzpicture}
\end{adjustbox}
\caption{The weight $w_{\ba}$ in the form \eqref{eq:bipyramid} is a bipyramid, i.e.\ two tetrahedra glued along a face (left). The pentagon identity \eqref{eq:pentagon} is the $2$-$3$ Pachner move, which turns it into three tetrahedra around a new internal edge whose charge $e_3$ is summed (right).}
\label{fig:bipyramid}
\end{figure}
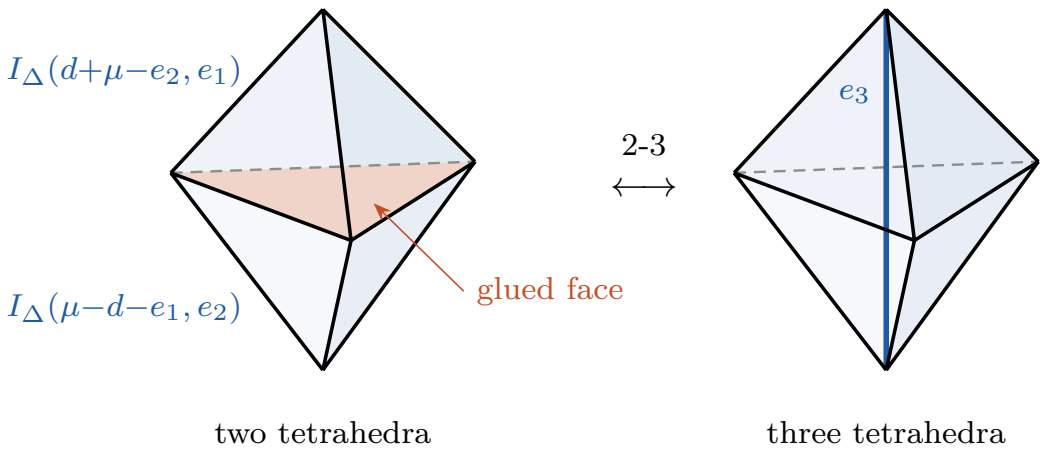

The weights are also directly related to the pentagon identity. For $0<\alpha<\frac12$ and every $\mu\in\Z$, the pentagon identity \eqref{eq:pentagon} turns the convolution \eqref{eq:w} into
\begin{multline}\label{eq:bipyramid}
w_{\ba}(n,d)=(-1)^d q^{-2\alpha\mu}\gamma_{\ba}\sum_{e_1-e_2=n-d}q^{\alpha(e_1+e_2)}\\
\times\Id(d+\mu-e_2,e_1)\,\Id(\mu-d-e_1,e_2).
\end{multline}
The two tetrahedron indices here represent two tetrahedra glued along a face. In other words, each Boltzmann weight is a bipyramid, and the pentagon identity acts on it as the $2$-$3$ Pachner move, see Figure~\ref{fig:bipyramid}.

\section{From Bailey pairs to Yang-Baxter equations}\label{sec:YBE}

In this section, we derive two Yang-Baxter equations from the star-star relation \eqref{eq:SSR}.

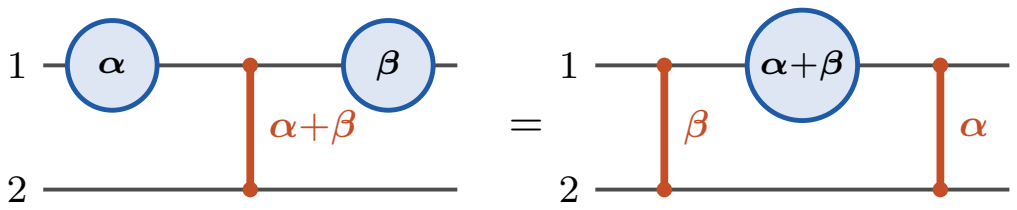
\begin{figure}[t]
\centering
\begin{adjustbox}{max width=0.78\columnwidth}
\begin{tikzpicture}[x=1cm,y=1cm]
\tikzset{Mop/.style={circle,draw=legc,fill=legc!15,line width=1pt,minimum size=6.5mm,inner sep=0pt,font=\scriptsize},
 rung/.style={barc,line width=1.6pt},
 strand/.style={black!70,line width=0.8pt}}
\begin{scope}
 \foreach \y/\l in {0.45/1,-0.45/2} {\draw[strand] (-1.5,\y)--(1.5,\y); \node[lab,left] at (-1.5,\y) {$\l$};}
 \node[Mop] at (-1.0,0.45) {$\ba$};
 \draw[rung] (0,0.45)--(0,-0.45); \fill[barc] (0,0.45) circle (1.6pt) (0,-0.45) circle (1.6pt);
 \node[barc,lab,right] at (0.02,0) {$\ba{+}\bb$};
 \node[Mop] at (1.0,0.45) {$\bb$};
\end{scope}
\node at (2.0,0) {$=$};
\begin{scope}[xshift=4.0cm]
 \foreach \y/\l in {0.45/1,-0.45/2} {\draw[strand] (-1.5,\y)--(1.5,\y); \node[lab,left] at (-1.5,\y) {$\l$};}
 \draw[rung] (-1.0,0.45)--(-1.0,-0.45); \fill[barc] (-1.0,0.45) circle (1.6pt) (-1.0,-0.45) circle (1.6pt);
 \node[barc,lab,right] at (-0.98,0) {$\bb$};
 \node[Mop,minimum size=8mm] at (0,0.45) {$\ba{+}\bb$};
 \draw[rung] (1.0,0.45)--(1.0,-0.45); \fill[barc] (1.0,0.45) circle (1.6pt) (1.0,-0.45) circle (1.6pt);
 \node[barc,lab,right] at (1.02,0) {$\ba$};
\end{scope}
\end{tikzpicture}
\end{adjustbox}
\caption{The star-triangle relation \eqref{eq:STRop}. Horizontal lines are the two factors of $V\otimes V$. The operator $\M$ (blue circle) acts on one factor, and $\D$ (red rung) couples the two factors through the weight $\wb$. Diagrams are read like operator products, from left to right.}
\label{fig:MD}
\end{figure}

\paragraph{Operators and the Bailey lemma.}
Let $V=\ell^2(\Z^2)$ with elements $f_n(m)$. On $V$ and $V\otimes V$ we introduce the operators
\begin{align}
\big(\M(\ba)f\big)_n(m)&=\frac{q^{\ang{\ba}}}{\gamma_{\ba}}\sum_{m'\in\Z}w_{\ba}(n,m-m')\,f_n(m'),\label{eq:M}\\
\big(\D_{12}(\ba)F\big)_{n_1,n_2}&(m_1,m_2)\nonumber\\
=q^{\ang{\ba}}\sum_{k\in\Z}&\wb_{\ba}(k,m_1-m_2)\,F_{n_1-k,n_2+k}(m_1,m_2).\label{eq:D}
\end{align}
The operator $\M$ keeps the mode $n$ fixed and acts as a convolution in the vertex spin, while $\D_{12}$ transfers a mode from the second factor to the first one. By \eqref{eq:inv}, $\D_{12}(\ba)\D_{12}(-\ba)=\one$. The operator $\M$ is defined for $\alpha>0$, and for $\mu=0$ it tends to the identity at the boundary of this domain,
\begin{equation}\label{eq:Mzero}
\mathop{\rm s\!-\!lim}_{\alpha\to0^+}\M\big((\alpha,0)\big)=\one .
\end{equation}
Indeed, $\gamma_{(\alpha,0)}^{-1}$ vanishes linearly in $\alpha$, and among the weights $w_{(\alpha,0)}(n,d)$ only those with $d=0$ have a compensating pole, so that $w_{(\alpha,0)}(n,d)/\gamma_{(\alpha,0)}\to\delta_{d,0}$. We therefore set $\M(\bs0)=\one$. In terms of these operators the star-star relation becomes the star-triangle relation
\begin{equation}\label{eq:STRop}
\M_1(\ba)\,\D_{12}(\ba+\bb)\,\M_1(\bb)=\D_{12}(\bb)\,\M_1(\ba+\bb)\,\D_{12}(\ba),
\end{equation}
valid for $\alpha,\beta>0$ and $\alpha+\beta<\eta$. The kernel identity behind \eqref{eq:STRop} is \eqref{eq:SSR} with the spectral pairs $(\ba,\bet-\ba-\bb,\bb)$. Pictorially, a rung moves through two circles, and circles and rungs exchange their roles, see Figure~\ref{fig:MD}.

The relation \eqref{eq:STRop} is precisely a Bailey lemma. Following \cite{Gahramanov:2022jxz}, we call two families $a,b\in V$ a Bailey pair with respect to $\ba$ if $b=\M(\ba)a$. We place the auxiliary data in the second factor, $(a\otimes\delta)_{n_1,n_2}(m_1,m_2)=a_{n_1}(m_1)\delta_{n_2,0}$, and define $a'=\D_{12}(\bb)(a\otimes\delta)$ and $b'=\D_{12}(-\ba)\M_1(\bb)\D_{12}(\ba+\bb)(b\otimes\delta)$. Then \eqref{eq:STRop} and the inversion relation give
\begin{equation}
\begin{aligned}
b'&=\D_{12}(-\ba)\M_1(\bb)\D_{12}(\ba+\bb)\M_1(\ba)(a\otimes\delta)\\
&=\M_1(\ba+\bb)\,a' .
\end{aligned}
\end{equation}
Thus $(a',b')$ is a Bailey pair with respect to $\ba+\bb$. The simplest seed $a_n(m)=\delta_{n,N}\delta_{m,M}$ reproduces \eqref{eq:SSR} itself, and the next step of the Bailey chain gives a four-leg star-star relation. Bailey pairs based directly on the pentagon identity for the tetrahedron index were constructed in \cite{Gahramanov:2025qrs}.

\paragraph{Vertex Yang-Baxter equation.}
It was observed in \cite{Derkachov:2012iv} that the star-triangle relation is the cubic Coxeter relation of the permutation group, and that a solution of the Yang-Baxter equation can be built from such operators. Here we follow the steps of \cite{Gahramanov:2015cva}. For the rapidities $\bs u\pm\bs g_1$ and $\bs v\pm\bs g_2$ of two strands put
\begin{equation}
\bsig_{a,b,c,d}=\bs u-\bs v+\epsilon_1\bs g_1+\epsilon_2\bs g_2,
\end{equation}
with $(\epsilon_1,\epsilon_2)=(-,-),(-,+),(+,-),(+,+)$, respectively. The $R$-operator is
\begin{equation}\label{eq:Rvertex}
R_{12}(\bs u,\bs g_1|\bs v,\bs g_2)=\D_{12}(\bsig_d)\,\M_1(\bsig_c)\,\M_2(\bsig_b)\,\D_{12}(\bsig_a).
\end{equation}
Its kernel is a product of four weights on the edges of a quadrilateral, and it conserves the total mode $n_1+n_2$. Suppose the real parts of $A_\pm=\bs u_1\pm\bs g_1$ lie above those of $B_\pm=\bs u_2\pm\bs g_2$, which lie above those of $C_\pm=\bs u_3\pm\bs g_3$, and that the largest minus the smallest is less than $\eta$. Then the operators \eqref{eq:Rvertex} are bounded and, with the shorthand $R_{ij}(a|b)=R_{ij}(\bs u_a,\bs g_a|\bs u_b,\bs g_b)$, they satisfy
\begin{equation}\label{eq:YBEvertex}
R_{23}(1|2)R_{12}(1|3)R_{23}(2|3)=R_{12}(2|3)R_{23}(1|3)R_{12}(1|2).
\end{equation}
Indeed, both sides are reduced words of length $12$ for the same permutation. By Matsumoto's theorem they are related by commutations and cubic moves. We found an explicit chain of $24$ commutations and $8$ cubic moves. Each cubic move is an application of \eqref{eq:STRop} with one rapidity from each of the blocks $A_\pm,B_\pm,C_\pm$, and the ordering above guarantees its hypotheses.\footnote{The chain contains no inversions, so no analytic continuation to negative parameters is needed.}

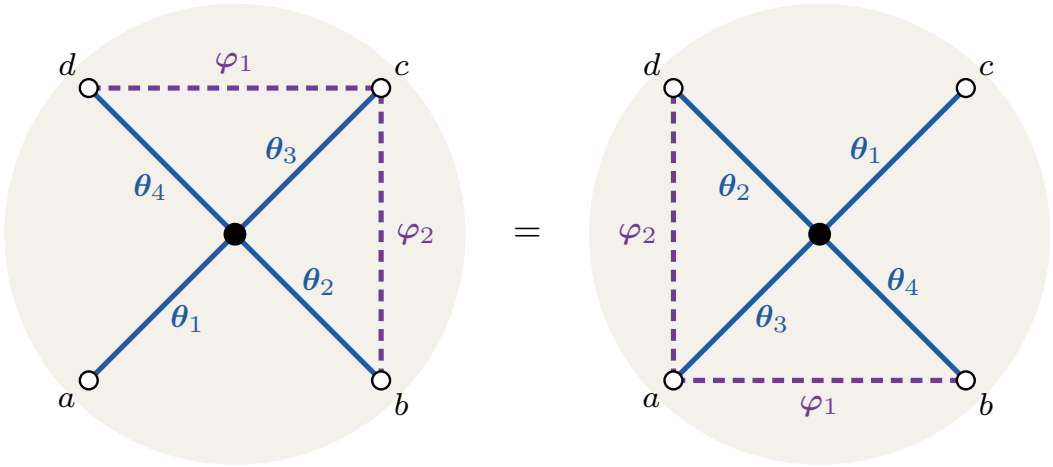
\begin{figure}[t]
\centering
\begin{adjustbox}{max width=0.8\columnwidth}
\begin{tikzpicture}[x=1cm,y=1cm]
\definecolor{phic}{RGB}{110,60,150}
\tikzset{phi/.style={phic,line width=1.3pt,densely dashed}}
\newcommand{\fourlegbase}{%
 \coordinate (a) at (-1.3,-1.3); \coordinate (b) at (1.3,-1.3); \coordinate (c) at (1.3,1.3); \coordinate (d) at (-1.3,1.3); \coordinate (g) at (0,0);
 \fill[facec!60] (0,0) circle (2.05);}
\begin{scope}
 \fourlegbase
 \draw[leg] (g)--(a) (g)--(b) (g)--(c) (g)--(d);
 \draw[phi] (d)--(c); \draw[phi] (b)--(c);
 \node[vint] at (g) {};
 \foreach \p in {a,b,c,d} \node[vext] at (\p) {};
 \node[lab,below left] at (a) {$a$}; \node[lab,below right] at (b) {$b$}; \node[lab,above right] at (c) {$c$}; \node[lab,above left] at (d) {$d$};
 \node[legc,lab] at (-0.42,-0.75) {$\bth_1$}; \node[legc,lab] at (0.75,-0.42) {$\bth_2$};
 \node[legc,lab] at (0.42,0.75) {$\bth_3$}; \node[legc,lab] at (-0.75,0.42) {$\bth_4$};
 \node[phic,lab,above] at (0,1.32) {$\bs\varphi_1$}; \node[phic,lab,right] at (1.32,0) {$\bs\varphi_2$};
\end{scope}
\node at (2.6,0) {$=$};
\begin{scope}[xshift=5.2cm]
 \fourlegbase
 \draw[leg] (g)--(a) (g)--(b) (g)--(c) (g)--(d);
 \draw[phi] (a)--(b); \draw[phi] (a)--(d);
 \node[vint] at (g) {};
 \foreach \p in {a,b,c,d} \node[vext] at (\p) {};
 \node[lab,below left] at (a) {$a$}; \node[lab,below right] at (b) {$b$}; \node[lab,above right] at (c) {$c$}; \node[lab,above left] at (d) {$d$};
 \node[legc,lab] at (-0.42,-0.75) {$\bth_3$}; \node[legc,lab] at (0.75,-0.42) {$\bth_4$};
 \node[legc,lab] at (0.42,0.75) {$\bth_1$}; \node[legc,lab] at (-0.75,0.42) {$\bth_2$};
 \node[phic,lab,below] at (0,-1.32) {$\bs\varphi_1$}; \node[phic,lab,left] at (-1.32,0) {$\bs\varphi_2$};
\end{scope}
\end{tikzpicture}
\end{adjustbox}
\caption{Baxter's four-leg relation, with $\sum_i\bth_i=2\bet$, $\bs\varphi_1=2\bet-\bth_3-\bth_4$ and $\bs\varphi_2=2\bet-\bth_2-\bth_3$. Solid edges are legs $w_{\bth_i}$ meeting at a summed centre, dashed edges carry $w_{\bs\varphi_1}$ and $w_{\bs\varphi_2}$. It is a composition of four star-triangle moves.}
\label{fig:fourleg}
\end{figure}

\paragraph{Twisted Yang-Baxter equation of IRF type.}
In 1997 Baxter showed that a star-star relation by itself leads to a Yang-Baxter equation of IRF type \cite{Baxter:1997tn}. Composing four star-triangle moves, one obtains his four-leg relation. It turns a star with four legs and two exterior edges into the same star rotated by half a turn, with the exterior edges moved to the opposite corner and no constant factor, see Figure~\ref{fig:fourleg}.

 In our case the four-leg relation holds on the connected domain where all legs have positive real parts, by analytic continuation from a real open set.

Four applications of the four-leg relation give Baxter's twisted Yang-Baxter equation for the checkerboard weights, with his parametrization at $\Gamma=2\Delta=2\bet$ and six rapidities $\bs\lambda,\bs\lambda',\bs\mu,\bs\mu',\bs\nu,\bs\nu'$. It holds as an identity of absolutely convergent kernels on an explicit convex region of the parameters.\footnote{Denote by $\bth_e$ the twelve edge parameters other than $\bs u=\bs\mu'-\bs\mu+\bet$ and $\bs v=\bs\mu-\bs\mu'+\bet$. The region is $\Omega=\{0<\Re\theta_e<\eta \text{ for all } e,\ |\Re(\mu'-\mu)|<\frac12\min_e(\eta-\Re\theta_e)\}$. The proof bounds the internal vertex spins by paths to the boundary, using $|w_{\bth}(n,d)|\le Ce^{-\epsilon|n|}q^{(\eta-\Re\theta)|d|}$, first near a real point and then on $\Omega$ by holomorphy.} As in \cite{Baxter:1997tn}, the equation formally gives commuting row-to-row transfer matrices of a checkerboard IRF model on the square lattice.

\section{Octahedral crossing kernel from the pentagon identity}\label{sec:octa}

The relation between solvable lattice models and knot invariants has a long history, see e.g.\ \cite{Wu:1992zzb}. For the $R$-operator \eqref{eq:Rvertex}, however, one obstacle is already visible. If all strands of a knot carry the same rapidities, then $\bsig_b=\bsig_c=\bs0$ and $\bsig_a=-\bsig_d$. By \eqref{eq:Mzero} both factors $\M$ in \eqref{eq:Rvertex} become the identity, and the inversion relation $\D_{12}(\bsig_d)\D_{12}(-\bsig_d)=\one$ gives $R|_{\rm knot}=\one$. Thus the crossing information is lost. In this section, we construct instead a crossing kernel without spectral parameter from four pentagon operators.

\paragraph{Pentagon operators.}
Let $\mathcal H=\ell^2(\Z^2)$ with orthonormal basis $|m,e\rangle$, $m,e\in\Z$.\footnote{This is $L^2(\Z\times\T)$ after Fourier transform in the circle variable.} On $\mathcal H$ we use the number operators $\hat m,\hat e$, with $\hat m|m,e\rangle=m|m,e\rangle$ and $\hat e|m,e\rangle=e|m,e\rangle$, and the shifts $Z,W$. We combine them into two pairs $\sq,\sP$, each with a $\Z$-valued and a $\T$-valued component,
\begin{equation}
\begin{gathered}
Z|m,e\rangle=|m,e+1\rangle,\qquad W|m,e\rangle=|m+1,e\rangle,\\
\sq=(\hat m,Z),\qquad \sP=(-\hat e,W).
\end{gathered}
\end{equation}
On $\mathcal H^{\otimes n}$ we write $\sq_i,\sP_i$ for the pairs acting on the $i$-th factor. For integers $a_i,b_i$ we consider the combination
\begin{equation}\label{eq:Xdef}
X=\sum_{i=1}^n\big(a_i\sP_i+b_i\sq_i\big),
\end{equation}
by which we mean the pair $X=(X_\Z,X_\T)$ with components
\begin{equation}
\begin{gathered}X_{\Z}=\sum_i(b_i\hat m_i-a_i\hat e_i),\\ X_{\T}=\big(-q^{-\frac12}\big)^{\sum_ia_ib_i}\prod_iZ_i^{b_i}W_i^{a_i}.\end{gathered}
\end{equation}
For such $X$ we define the analogue of the quantum dilogarithm of Faddeev and Kashaev \cite{Faddeev:1993rs},
\begin{equation}
\psi_\alpha(X)=\sum_{d\in\Z}\Id(X_\Z,d)\,q^{\alpha d}X_\T^d .
\end{equation}
At the level of matrix elements it satisfies the pentagon relation
\begin{equation}\label{eq:psipentagon}
\psi_\alpha(\sP)\,\psi_\beta(\sq)=\psi_\beta(\sq)\,\psi_{\alpha+\beta}(\sP+\sq)\,\psi_\alpha(\sP),
\end{equation}
which at zero angles is exactly the five-term identity \eqref{eq:fiveterm}.

Let $U_{12}$ be the operator of \cite{Kashaev:1996rz}, which acts as $|m_1,e_1;m_2,e_2\rangle\mapsto|m_1-m_2,e_1;m_2,e_1+e_2\rangle$. Following \cite{Kashaev:1998qt}, we define $S_{12}(\alpha)=U_{12}\,\psi_\alpha(\sq_1+\sP_2-\sq_2)^{-1}$. Explicitly,
\begin{multline}\label{eq:Sexplicit}
S(\alpha)|m_1,e_1;m_2,e_2\rangle\\=\sum_{k\in\Z}(-1)^kq^{(\alpha-\frac12)k}\,\Id(m_1-m_2-e_2,-k)\\
\times|m_1-m_2-k,\,e_1+k;\,m_2+k,\,e_1+e_2\rangle .
\end{multline}
This operator satisfies the pentagon equation with spectral angles, $S_{12}(a)S_{13}(a+c)S_{23}(c)=S_{23}(c)S_{12}(a)$.

\paragraph{Heisenberg double.}
A crossing kernel requires more than one pentagon operator. Kashaev showed that the Drinfeld double can be realized inside the tensor square of the Heisenberg double \cite{Kashaev:1995heis}. As a result, the universal $R$-matrix factorizes into four canonical elements, and the Yang-Baxter equation follows from eight pentagon-type relations, see also \cite{Shibuya:2026amv}. We realize this construction with the kernels
\begin{equation}\label{eq:SpSpp}
\begin{gathered}\St(\alpha)=S(\alpha)^t,\\ S'(\alpha)=\big(S^{-1}(\alpha-\tfrac12)\big)^{t_1},\qquad S''(\alpha)=\big(S^{-1}(\alpha-\tfrac12)\big)^{t_2},\end{gathered}
\end{equation}
where the transpositions act on the indicated labels in the basis $|m,e\rangle$. In closed form,
\begin{align}
S'(\alpha)|\bs x\rangle&=\sum_{k}\Id(m_1-m_2+e_1-e_2,-k)\nonumber\\
&\times q^{(\alpha-\frac12)k}|m_1-m_2,\,e_1-k;\,m_2+k,\,e_2-e_1\rangle,\\
S''(\alpha)|\bs x\rangle&=\sum_{k}q^{(\alpha-\frac12)k}\Id(m_1-e_2,-k)\nonumber\\
&\times|m_1+m_2-k,\,e_1+k;\,m_2-k,\,e_1+e_2+k\rangle,
\end{align}
where $|\bs x\rangle=|m_1,e_1;m_2,e_2\rangle$.
Let each space carry an angle $\theta_i$ and every operator on the spaces $i,j$ the angle $\theta_i-\theta_j$. Then the eight relations read
\begin{gather}
S_{12}S_{13}S_{23}=S_{23}S_{12},\qquad S'_{12}S'_{13}S_{23}=S_{23}S'_{12},\nonumber\\
\St_{12}S'_{23}=S'_{23}S'_{13}\St_{12},\qquad S_{12}S''_{13}S''_{23}=S''_{23}S_{12},\nonumber\\
S''_{12}\St_{23}=\St_{23}S''_{13}S''_{12},\qquad S'_{12}\St_{13}S''_{23}=S''_{23}S'_{12},\nonumber\\
S''_{12}S'_{23}=S'_{23}S_{13}S''_{12},\qquad \St_{12}\St_{23}=\St_{23}\St_{13}\St_{12}.\label{eq:mixed}
\end{gather}
All of them reduce to the five-term identity. Namely, equating the output labels of the two sides fixes all shifts up to one free integer $d$. For each relation one finds integers $X,Y$, linear in the input labels, such that the matrix elements become
\begin{multline}
\Id(X,-u)\Id(Y+u,-v)=\sum_{d\in\Z}(-q^{-\frac12})^d\\
\times\Id(Y,-v-d)\Id(X+Y-v-d,d)\Id(X-v,-u-d),
\end{multline}
where $u,v$ are the shifts on the two-factor side. This is \eqref{eq:fiveterm}.

\begin{figure}[t]
\centering
\begin{adjustbox}{max width=0.8\columnwidth}
\begin{tikzpicture}[x=1cm,y=1cm,line join=round]
\begin{scope}
 \fill[facec!60] (0,0) circle (2.0);
 \draw[line width=1.6pt,black!80,-{Stealth[length=3mm]}] (1.45,-1.45)--(-1.45,1.45);
 \draw[line width=6pt,facec!60] (-0.35,-0.35)--(0.35,0.35);
 \draw[line width=1.6pt,black!80,-{Stealth[length=3mm]}] (-1.45,-1.45)--(1.45,1.45);
 \node[lab,below left] at (-1.45,-1.45) {$(1,\tilde1)$};
 \node[lab,below right] at (1.45,-1.45) {$(2,\tilde2)$};
 \node[lab,align=center] at (0,1.05) {N\\[2pt]$S''_{1\tilde2}$};
 \node[lab,align=center] at (-1.1,0) {W\\[2pt]$S_{12}$};
 \node[lab,align=center] at (1.1,0) {E\\[2pt]$\St_{\tilde1\tilde2}$};
 \node[lab,align=center] at (0,-1.05) {S\\[2pt]$S'_{\tilde12}$};
 \node at (0,-2.55) {(a)};
\end{scope}
\begin{scope}[xshift=5.4cm]
 \coordinate (T) at (0,1.75); \coordinate (Bt) at (0,-1.75);
 \coordinate (E1) at (-1.6,-0.05); \coordinate (E2) at (0.55,-0.55); \coordinate (E3) at (1.6,0.05); \coordinate (E4) at (-0.55,0.5);
 \fill[legc!8] (T)--(E1)--(E2)--cycle; \fill[legc!14] (T)--(E2)--(E3)--cycle;
 \fill[legc!4] (Bt)--(E1)--(E2)--cycle; \fill[legc!10] (Bt)--(E2)--(E3)--cycle;
 \draw[black!40,densely dashed,line width=0.6pt] (T)--(E4)--(Bt) (E1)--(E4)--(E3);
 \draw[barc,line width=1.3pt,densely dashed] (T)--(Bt);
 \draw[line width=0.8pt] (T)--(E1)--(Bt)--(E3)--cycle (T)--(E2)--(Bt) (E1)--(E2)--(E3);
 \node[barc,lab,anchor=west] (ce) at (0.6,1.55) {crossing edge};
 \draw[barc,-{Stealth[length=1.6mm]}] (ce.south west)--(0.08,1.05);
 \node[lab,above] at (T) {$p$}; \node[lab,below] at (Bt) {$q$};
 \node at (0,-2.55) {(b)};
\end{scope}
\end{tikzpicture}
\end{adjustbox}
\caption{(a) The octahedral crossing kernel \eqref{eq:Roct}. Each strand carries two spaces, and the strands are oriented upwards. At a positive crossing the incoming left strand passes over the right one. (b) The four tetrahedra form an octahedron around the crossing edge, which joins the two poles $p$ and $q$.}
\label{fig:octa}
\end{figure}
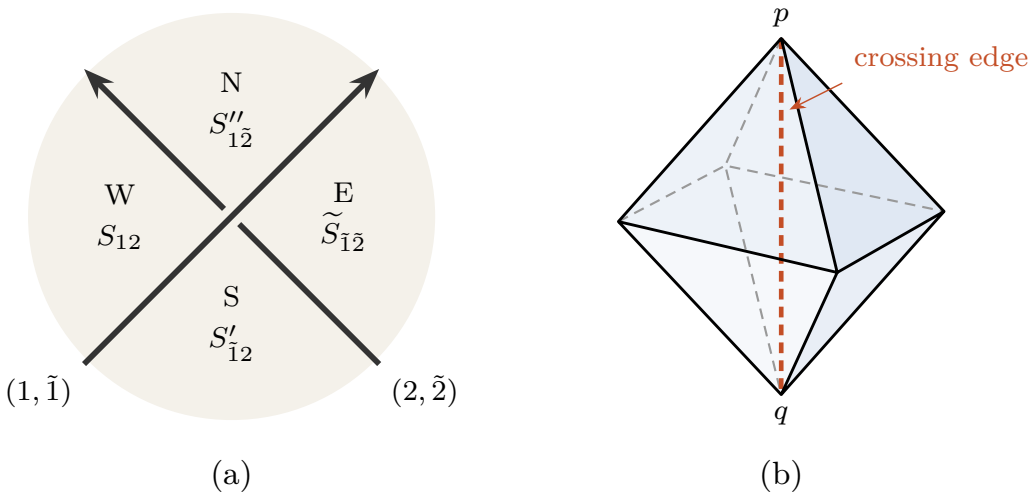

\paragraph{The crossing kernel.}
Each strand carries two spaces $(i,\tilde\imath)$. Following Kashaev \cite{Kashaev:1995heis}, we define the octahedral crossing kernel
\begin{multline}\label{eq:Roct}
R_{(1\tilde1),(2\tilde2)}=S''_{1\tilde2}(\theta_1-\theta_{\tilde2})\,S_{12}(\theta_1-\theta_2)\\
\times\St_{\tilde1\tilde2}(\theta_{\tilde1}-\theta_{\tilde2})\,S'_{\tilde12}(\theta_{\tilde1}-\theta_2).
\end{multline}
These are four tetrahedra, i.e.\ one octahedron, placed at the north, west, east and south corners of the crossing, see Figure~\ref{fig:octa}. The idea of an octahedron at each crossing goes back to Kashaev's link invariant \cite{Kashaev:1995link} and its geometric interpretation \cite{Hikami:2001hyp,Baseilhac:2011kash}. For finite-dimensional Hopf algebras, one canonical element of the Heisenberg double was attached to each tetrahedron of the octahedral triangulation of a tangle complement in \cite{Suzuki:2016uqi}.

Let $H_i=\{\theta_i,\theta_{\tilde\imath}\}$ be real angle sets with $\min H_i\ge\max H_{i+1}$ and $\max H_1-\min H_3<\frac12$. Then the operators \eqref{eq:Roct} are bounded and satisfy
\begin{equation}\label{eq:YBEoct}
R_{12}R_{13}R_{23}=R_{23}R_{13}R_{12}
\end{equation}
on $(\mathcal H\otimes\mathcal H)^{\otimes3}$. When all angles coincide, each crossing operator is unitary. Indeed, each of $S,S',S''$ is a bijection of the label lattice followed by a convolution along a primitive direction, whose Fourier multiplier is $\Iq[M,\pm q^{1/2-\alpha}z]$ with $|z|=1$. By \eqref{eq:Iqrel} this multiplier is bounded for $0\le\alpha<\frac12$ and has modulus one at $\alpha=0$. Under the stated ordering every factor carries an angle in this range, so the eight relations \eqref{eq:mixed} hold for bounded operators, and Kashaev's factorization argument gives \eqref{eq:YBEoct}.\footnote{We have also checked \eqref{eq:YBEoct} directly as a $q$-series.}

On knots all strands carry equal angles, so that $S$ and $\St$ get angle zero. Unlike \eqref{eq:Rvertex}, the octahedral kernel is not trivial at these values.

\section{Braid closures and the 3D index}\label{sec:knots}

In this section, we study the closure of the octahedral crossing kernel on braids. We compare it with the 3D index of a knot $K$, computed from an ideal triangulation $\mathcal T$ of $S^3\setminus K$ with $N$ tetrahedra by the formula \cite{Dimofte:2011py,Garoufalidis:2012ix}
\begin{equation}\label{eq:GHRS}
I_{\mathcal T}(0)=\sum_{k\in\Z^{N-1}}\big(-q^{\frac12}\big)^{\nu\cdot k}\prod_j\Id\big(-b_j\cdot k,\,a_j\cdot k\big).
\end{equation}
Here $a=z-z'$ and $b=z''-z'$ are the shape exponents in the gluing equations, and $\nu_e=2-\#\{z'\text{-slots of } e\}$.\footnote{The sign in $(-q^{1/2})^{\nu\cdot k}$ is essential: without it the result depends on the labelling of the quads.}

\paragraph{The naive closure diverges.}
Consider the figure-eight knot $4_1$ as the closure of the braid $\sigma_1\sigma_2^{-1}\sigma_1\sigma_2^{-1}$ at zero angles, with $\sigma=PR$, where $P$ is the permutation. Cut one strand and set its labels to zero. Every factor contributes one tetrahedron index times Kronecker deltas. Solving the deltas over $\Z$, one obtains a sum over a $14$-dimensional lattice of a product of $16$ tetrahedron indices. This sum diverges. Indeed, there is a two-parameter cone of states on which the summand is
\begin{equation}\label{eq:flatcone}
\Id(0,0)^{12}\,\Id(0,\ell)^2\,\Id(0,h)^2,\qquad \ell,h\ge0,
\end{equation}
and every term has constant coefficient one.

\paragraph{Octahedral decomposition.}
To understand the divergence, let us look at the combinatorics of the closed state sum. Directions in the charge lattice that change the arguments of as few tetrahedra as possible are the edges of a triangulation: one edge for each region of the diagram, one for each crossing, and one for each over- and under-arc. Their incidences are those of the octahedral decomposition of $S^3\setminus(K\cup\{p,q\})$ due to D.~Thurston \cite{Thurston:1999hyp}, with $4n$ tetrahedra for a diagram with $n$ crossings. The over-arcs meet the pole $p$ and the under-arcs the pole $q$. The divergence comes from the two extra vertices.

This identification can be made precise. For an alternating braid, oriented upwards, let $l,r$ be the region labels on the left and right of a segment and $O,U$ the labels of its over- and under-arcs. We set
\begin{equation}\label{eq:wire}
(m,e;\widetilde m,\widetilde e)=(l-O,U-l;\,r-O,U-r).
\end{equation}
Then the assignments satisfying all crossing deltas, with zero strand charge $\widetilde m+\widetilde e-m-e$, are in bijection with integer labels on the regions, crossings and arcs, modulo a common translation. By a corner we mean one of the four tetrahedra of the octahedron at a crossing. At a corner let $D$ be the sum of its crossing and region labels, $H$ the sum of the two arcs centred at the crossing and $F$ the sum of the two arcs ending beside the corner, see Figure~\ref{fig:labels}. These three sums are the labels of the three pairs of opposite edges of the tetrahedron.

\begin{figure}[t]
\centering
\begin{adjustbox}{max width=0.93\columnwidth}
\begin{tikzpicture}[x=1cm,y=1cm]
\begin{scope}
 \fill[facec!60] (-1.2,-1.6) rectangle (1.2,1.6);
 \draw[line width=1.5pt,black!80,-{Stealth[length=2.5mm]}] (0,-1.5)--(0,1.5);
 \node[fspin] at (-0.7,0.1) {$l$}; \node[fspin] at (0.7,0.1) {$r$};
 \node[lab,legc,anchor=west] at (0.08,0.9) {$O$};
 \node[lab,barc,anchor=west] at (0.08,-0.9) {$U$};
 \node[lab,align=center] at (0,-2.35) {$m=l-O,\ \ e=U-l$\\[1pt] $\widetilde m=r-O,\ \ \widetilde e=U-r$};
 \node at (0,-3.25) {(a)};
\end{scope}
\begin{scope}[xshift=4.0cm]
 \fill[facec!60] (0,0) circle (1.7);
 \draw[line width=1.5pt,black!80,-{Stealth[length=2.5mm]}] (1.25,-1.25)--(-1.25,1.25);
 \draw[line width=6pt,facec!60] (-0.3,-0.3)--(0.3,0.3);
 \draw[line width=1.5pt,black!80,-{Stealth[length=2.5mm]}] (-1.25,-1.25)--(1.25,1.25);
 \fill[black] (0,0) circle (1.4pt);
 \node[lab,anchor=west] at (0.12,0.02) {$C$};
 \node[fspin] at (-1.05,0) {$W$}; \node[fspin] at (1.05,0) {$E$};
 \node[fspin] at (0,-1.05) {$S$}; \node[fspin] at (0,1.05) {$N$};
 \node[lab,anchor=north east] at (-1.25,-1.25) {$L,\,a$};
 \node[lab,anchor=north west] at (1.25,-1.25) {$R,\,b$};
 \node[lab,anchor=south east] at (-1.3,1.3) {$R,\,c$};
 \node[lab,anchor=south west] at (1.3,1.3) {$L,\,d$};
 \node at (0,-3.25) {(b)};
\end{scope}
\begin{scope}[xshift=8.0cm]
 \node[lab] at (0,0) {%
 \begin{tabular}{@{}cccc@{}}
 \toprule
 corner & $D$ & $H$ & $F$\\
 \midrule
 S & $C{+}S$ & $L{+}R$ & $a{+}b$\\
 W & $C{+}W$ & $L{+}R$ & $a{+}c$\\
 E & $C{+}E$ & $L{+}R$ & $b{+}d$\\
 N & $C{+}N$ & $L{+}R$ & $c{+}d$\\
 \bottomrule
 \end{tabular}};
 \node at (0,-3.25) {(c)};
\end{scope}
\end{tikzpicture}
\end{adjustbox}
\caption{(a) Labels at a segment of an upward alternating braid: the regions $l,r$ on its two sides and the over- and under-arcs $O,U$ containing it, as in \eqref{eq:wire}. (b) Labels at a positive crossing: the regions $W,S,E,N$, the crossing $C$, the arcs $L,R$ centred at the crossing and the arcs $a,b,c,d$ ending there. Each segment carries one centred and one ending arc, as indicated at its outer end. (c) The three opposite-edge sums at each corner.}
\label{fig:labels}
\end{figure} Then the zero-angle entries of $S,\St,S',S''$ are
\begin{equation}\label{eq:rawtable}
\begin{array}{c|ccc}
 &m_j&e_j&W_j\\ \hline
 \text{west or east}&D-H&F-D&t^{e_j}\Id(m_j,e_j)\\
 \text{south or north}&F-H&D-F&(-t)^{e_j}\Id(m_j,e_j)
\end{array}
\end{equation}
with $t=-q^{1/2}$. In terms of the symmetric weight $J(A,B,C)=t^{-B}\Id(B-C,A-B)$ of \cite{Garoufalidis:2012ix}, one finds
\begin{equation}\label{eq:localmeasure}
\varepsilon_j\,t^{-G_j}\,W_j=J(D_j,F_j,H_j),
\end{equation}
where $(G_j,\varepsilon_j)=(F_j,1)$ at the west and east corners and $(D_j,(-1)^{D_j-F_j})$ at the south and north corners. Thus each raw kernel entry differs from the symmetric tetrahedron weight by a local monomial.\footnote{The monomial is carried by the two ending arcs at the west and east corners and by the crossing and region edges at the south and north corners.}

The remaining ingredient is the measure on the edges. Replace $q^{e_3}$ in \eqref{eq:pentagon} by a universal weight $w(e_3)$. If the identity holds for all boundary data and the series $\sum_kw(k)\Id(M,k)z^k$ converge on an annulus meeting $1<|z|<q^{-1}$, then $w(k)=q^k=t^{2k}$. Thus the pentagon itself fixes the edge measure of the 3D index.

\paragraph{Collapse.}
The collapse of the octahedral decomposition to an ideal triangulation of the knot complement goes back to \cite{Yokota:2002pot}, see also \cite{Kim:2016oct}. We follow Garoufalidis and Yoon \cite{Garoufalidis:2024yoon}, see also \cite{Pierson:2026alt} for reduced alternating braids. One chooses a segment $s$ of the diagram such that the far ends of its over-arc $o$ and under-arc $u$ are different crossings. Then one removes all tetrahedra that contain one of the two regions adjacent to $s$, the arc $o$ or the arc $u$, and identifies certain over-, under-, crossing and region edges. Let $T$ be the surviving corners and give the identified edges the same integer $k_X$. By \eqref{eq:localmeasure},
\begin{multline}\label{eq:corrected}
\varepsilon_T\,t^{\,2\sum_X k_X-\sum_{j\in T}G_j}\prod_{j\in T}W_j\\
=t^{2\sum_X k_X}\prod_{j\in T}J(D_j,F_j,H_j)\\=t^{\nu\cdot k}\prod_{j\in T}\Id(-b_j\cdot k,a_j\cdot k),
\end{multline}
where $\varepsilon_T=\prod_{j\in T}\varepsilon_j$. The right-hand side is the summand of \eqref{eq:GHRS}. We denote the resulting sum over the identified classes by $Z_{D,s}[R]$.

The deletion and the identifications can also be read off from the crossing factors themselves. Let the labels of the two regions and two arcs adjacent to $s$ tend to infinity along a direction $v$, keeping all other labels fixed. Since $P(A,B,C)=t^{\min(A,B,C)}J(A,B,C)$ satisfies
\begin{equation}
\lim_{N\to\infty}P(\lambda N+a,\mu N+b,\mu N+d)=\delta_{b,d},\qquad \lambda>\mu,
\end{equation}
each moving factor becomes a projection. The stationary factors are exactly the survivors, and the two directions $v=(2,2,1,1)$ and $(1,1,2,1)$ impose precisely the edge identifications of the collapse.\footnote{This holds under incidence conditions on the crossing network, which we have checked for all admissible segments of the three braids considered here.}

\begin{figure}[t]
\centering
\begin{adjustbox}{max width=0.93\columnwidth}
\begin{tikzpicture}[x=1cm,y=1cm]
\begin{scope}[yshift=-4.4cm]
 \tikzset{st/.style={line width=1.5pt,black!80},halo/.style={line width=6pt,white,shorten <=4.6mm,shorten >=4.6mm}}
 \newcommand{\crsU}[3]{%
  \ifnum#3=1
   \draw[st] (#1,#2) to[out=90,in=-90] (#1+1,#2+1);
   \draw[halo] (#1+1,#2) to[out=90,in=-90] (#1,#2+1);
  \else
   \draw[st] (#1+1,#2) to[out=90,in=-90] (#1,#2+1);
   \draw[halo] (#1,#2) to[out=90,in=-90] (#1+1,#2+1);
  \fi}
 \newcommand{\crsO}[3]{%
  \ifnum#3=1 \draw[st] (#1+1,#2) to[out=90,in=-90] (#1,#2+1);
  \else \draw[st] (#1,#2) to[out=90,in=-90] (#1+1,#2+1); \fi}
 \crsU{1}{0}{1} \crsU{0}{1.4}{0} \crsU{1}{2.8}{1} \crsU{0}{4.2}{0}
 \fill[facec!70] (2,-0.6)--(2,0) .. controls (2,0.2768) and (1.75,0.3884) .. (1.5,0.5) .. controls (1.75,0.6116) and (2,0.7232) .. (2,1)
   --(2,2.8) .. controls (2,3.0768) and (1.75,3.1884) .. (1.5,3.3) .. controls (1.75,3.4116) and (2,3.5232) .. (2,3.8)
   --(2,5.2) to[out=90,in=90] (2.9,5.2)--(2.9,-0.6) to[out=-90,in=-90] (2,-0.6)--cycle;
 \foreach \y in {0,2.8} \draw[st,shorten >=2.2mm] (2,\y+1) .. controls (2,\y+0.7232) and (1.75,\y+0.6116) .. (1.5,\y+0.5);
 \crsO{1}{0}{1} \crsO{0}{1.4}{0} \crsO{1}{2.8}{1} \crsO{0}{4.2}{0}
 \draw[st] (0,-0.6)--(0,1.4) (0,2.4)--(0,4.2);
 \draw[st] (1,-0.6)--(1,0) (1,1)--(1,1.4) (1,2.4)--(1,2.8) (1,3.8)--(1,4.2);
 \draw[st] (2,-0.6)--(2,0) (2,1)--(2,2.8) (2,3.8)--(2,5.2);
 \foreach \i/\X in {0/4.0,1/3.45,2/2.9}{
   \draw[st] (\i,5.2) to[out=90,in=90] (\X,5.2)--(\X,-0.6) to[out=-90,in=-90] (\i,-0.6);}
 \node[lab,barc] at (2.45,0.5) {$c_0$};
 \node[lab,barc] at (-0.45,1.9) {$c_1$};
 \node[lab,barc] at (2.45,3.3) {$c_2$};
 \node[lab,barc] at (-0.45,4.7) {$c_3$};
 \fill[legc] (1.0,3.3) circle (2.3pt);
 \fill[legc] (1.0,4.7) circle (2.3pt);
 \draw[-{Stealth[length=2mm]},black!50,line width=0.8pt] (-1.2,0.0)--(-1.2,1.6);
 \node at (1.45,-2.2) {(a)};
\end{scope}
\begin{scope}[xshift=7.4cm,yshift=-2.4cm]
 \tikzset{ex/.style={legc,line width=1.6pt},ey/.style={barc,line width=1.6pt},exd/.style={legc,line width=1.2pt,densely dashed},eyd/.style={barc,line width=1.2pt,densely dashed}}
 \newcommand{\tetra}[2]{%
  \begin{scope}[xshift=#1]
   \coordinate (A) at (0,1.3); \coordinate (B) at (-1.05,-0.55); \coordinate (C) at (1.05,-0.55); \coordinate (D) at (0.2,-0.05);
   \fill[black!4] (A)--(B)--(C)--cycle;
   \draw[exd] (C)--(D); \draw[eyd] (B)--(D); \draw[eyd] (A)--(D);
   \draw[ex] (A)--(B); \draw[ex] (A)--(C); \draw[ey] (B)--(C);
   \foreach \p in {A,B,C} \fill (\p) circle (1.2pt);
   \node[lab] at (0,-1.0) {#2};
  \end{scope}}
 \tetra{-1.35cm}{$S^{-1}$ at $c_2$}
 \tetra{1.35cm}{$\St$ at $c_3$}
 \draw[ex] (-1.5,2.05)--(-1.0,2.05); \node[lab,right] at (-0.95,2.05) {$X$};
 \draw[ey] (0.3,2.05)--(0.8,2.05); \node[lab,right] at (0.85,2.05) {$Y$};
 \node at (0,-4.2) {(b)};
\end{scope}
\end{tikzpicture}
\end{adjustbox}
\caption{(a) The figure-eight knot as a closed 3-braid, with one octahedron at each crossing $c_0,\dots,c_3$. Read from bottom to top, the braid word is $\sigma_2^{-1}\sigma_1\sigma_2^{-1}\sigma_1$, which is conjugate to $\sigma_1\sigma_2^{-1}\sigma_1\sigma_2^{-1}$. The shaded region and the outer region are the two bigons. (b) After the collapse at one admissible segment only two of the sixteen tetrahedra survive, marked by dots in (a). Their edges fall into two classes $X$ (blue) and $Y$ (red), and the three pairs of opposite edges are $(XX,XY,YY)$, as in W.~Thurston's triangulation of the figure-eight knot complement.}
\label{fig:41}
\end{figure}
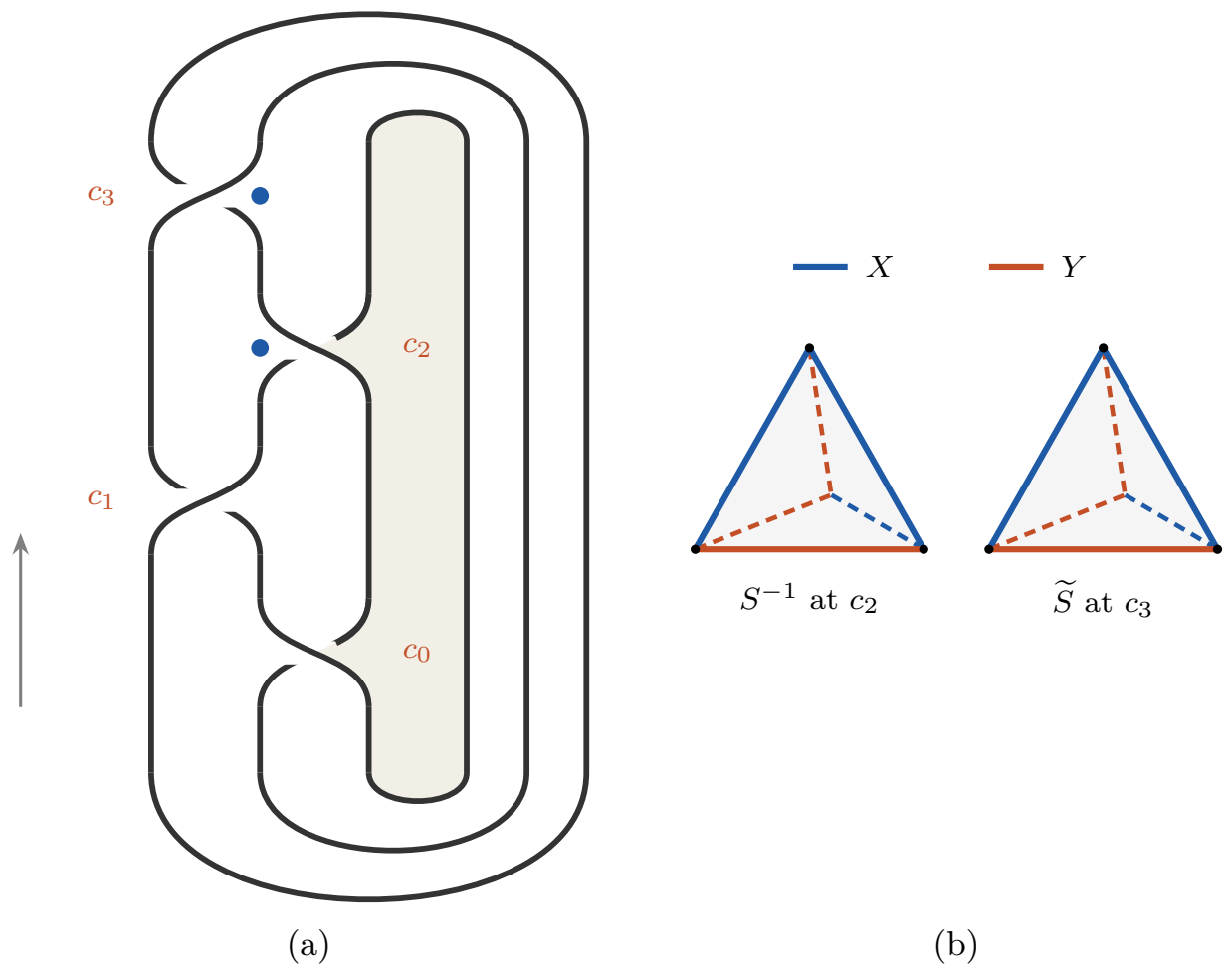

\paragraph{The figure-eight knot.}
For $4_1$ there are four admissible segments. In each case two tetrahedra survive, both at west or east corners, and their edges fall into two classes $X,Y$, see Figure~\ref{fig:41}. With $n=k_X-k_Y$ the two surviving entries have arguments $(-n,2n)$ and $(n,-2n)$, and the monomials in \eqref{eq:corrected} cancel. Triality then gives
\begin{multline}\label{eq:41result}
\sum_{n\in\Z}\Id(n,n)^2=I_{4_1}(0)\\
=1-2q-3q^2+2q^3+8q^4+18q^5+18q^6+14q^7-\dots
\end{multline}
to all orders, for all four segments.\footnote{A naive cut, which keeps only the label permutations at the discarded corners, gives a different series, $1-4q-5q^2+\dots$. Thus the edge identifications of the collapse are essential.} With a choice of lift, the charged closure gives $\sum_n\Id(-n-x,2n)\Id(n+x,-2n)=I_{4_1}(2x,0)$ in the meridian normalization of \cite{Garoufalidis:2016ghhr}.

\paragraph{Six-crossing knots.}
For alternating diagrams every over- and under-arc passes through two crossings, so that only the simplest cases of the collapse occur. We therefore consider the knots $6_2$ and $6_3$, which are closures of the alternating 3-braids
\begin{equation}
6_2:\ \sigma_1^{-1}\sigma_2\sigma_1^{-1}\sigma_2^3,\qquad 6_3:\ \sigma_1^{-1}\sigma_2^2\sigma_1^{-2}\sigma_2 .
\end{equation}
In the two collapses treated exactly below, in contrast with $4_1$, four of the eight surviving corners lie at south or north corners, so both rows of \eqref{eq:rawtable} enter. The results are collected in Table~\ref{tab:results}. For one segment of each knot the collapsed sum agrees with the 3D index of a SnapPy triangulation \cite{SnapPy} to all orders.\footnote{The proof has two parts. A lower bound for the degree, which is linear on the chambers of a hyperplane arrangement and positive on all extreme rays, shows that the collapsed sums are locally finite. Then eliminations by the pillow and pentagon identities, followed by integral changes of variables, reduce them to the reference sums. All steps are certified by integer linear algebra.} For all other admissible segments, ten for $6_2$ and nine for $6_3$, we have checked the agreement through $q^3$.

\begin{table}[t]
\centering\small
\begin{tabular}{@{}l@{\hspace{10pt}}l@{\hspace{8pt}}l@{}}
\toprule
$K$ & $I_K(0)$ & agreement\\
\midrule
$4_1$ & $1-2q-3q^2+2q^3+8q^4+\dots$ & exact, all 4\\
$6_2$ & $1-6q+15q^2+42q^3-46q^4+\dots$ & exact, 1\\
 & & to $q^3$, other 10\\
$6_3$ & $1-6q+33q^2+22q^3-283q^4+\dots$ & exact, 1\\
 & & to $q^3$, other 9\\
\bottomrule
\end{tabular}
\caption{The collapsed octahedral state sums compared with the 3D index computed from geometric triangulations by \eqref{eq:GHRS}. The last column gives the agreement and the number of admissible segments. ``Exact'' means equality to all orders.}
\label{tab:results}
\end{table}

These results lead us to the following conjecture. For alternating braid diagrams $D$ of a hyperbolic knot $K$, every admissible segment $s$ whose collapsed triangulation is 1-efficient in the sense of \cite{Garoufalidis:2013axa} gives
\begin{equation}\label{eq:conjecture}
Z_{D,s}[R]=I_K(0).
\end{equation}
For $4_1$ it holds for all admissible segments by \eqref{eq:41result}, and for $6_2$ and $6_3$ it is supported by Table~\ref{tab:results}. A proof would imply independence of the choice of braid and segment within this class.

\section{Partial traces and stabilization}\label{sec:markov}

The collapse removes the two poles by hand. A knot invariant from the crossing kernel would instead require a trace on braids, compatible with conjugation and stabilization. Here we describe what can be proved directly for the zero-angle crossing operator $B=PR$.

\paragraph{Stabilization.}
For $c\in\Z$ let $\mathcal K_c$ be the closed span of the strand states $|m,e;s\rangle_c=|m,e;m+s,e-s+c\rangle$, where $c$ is the strand charge and $s=\widetilde m-m$. The crossing exchanges the strand charges and preserves the total $s$. For $0<\alpha<1$ we define a weighted contraction on the last strand,
\begin{equation}
\mathcal E_{\alpha,c}(X)=\sum_{n,f,r\in\Z}q^{\alpha(r-c/2)}(\one\otimes{}_c\langle n,f;r|)X(\one\otimes|n,f;r\rangle_c).
\end{equation}
Then on every fixed charge sector
\begin{equation}\label{eq:abelmain}
\mathop{\rm s\!-\!lim}_{\alpha\uparrow1}\mathcal E_{\alpha,c}(B^{\pm1})=\one_{\mathcal K_c},
\end{equation}
so a single positive or negative stabilization can be removed from any braid word. The proof reduces the $r$ sum to an Abel mean of a convolution kernel which concentrates at the identity. The limit is strong but not uniform.\footnote{At $\alpha=1$ the same identity holds if each crossing entry is formed before summing, since $a_j=q^j\Id(0,j)$ satisfies $\sum_ja_j=0$ and $\sum_jja_j=1$, as follows from the zero of $\Iq[0,qw]$ at $w=1$.}

\paragraph{Cyclicity and the unknot.}
With these estimates one can prove cyclicity of weighted traces on restricted domains: for a trace-class insertion and one auxiliary crossing, and for sums over orbits of the translation symmetries of a closed braid with a summable insertion. The unmarked closure, however, still diverges. Already for the two-strand unknot, the orbit sum at fixed total jump $S$ is
\begin{equation}\label{eq:oneorbit}
\mathcal T_{2,S}(B^{\pm1})=q^{S-3c/2}\frac{q^{\max(c,0)}}{1-q^{|c|}},\qquad c\ne0,
\end{equation}
which diverges when summed over $S$, while for $c=0$ the diagonal terms do not decay. Moreover, a positive tracial state compatible with stabilization with factor one would take the value one on every braid. A nontrivial closure of this kind must therefore leave the class of positive tracial states.

\section{Conclusions}\label{sec:concl}

In this work, we have studied two integrable structures built from the tetrahedron index. The first is an integer-spin star-star relation, from which we derived a Bailey lemma and two Yang-Baxter equations as identities of absolutely convergent kernels. The second is the octahedral crossing kernel \eqref{eq:Roct}, which satisfies the Yang-Baxter equation as an identity of bounded operators. After the geometric collapse, its braid closures reproduce the 3D index of $4_1$ for all admissible segments and of $6_2$ and $6_3$ for one segment each, and agree with it through $q^3$ for the remaining segments.

There are several directions that we wish to pursue in the future. It would be interesting to prove the conjecture \eqref{eq:conjecture} for all alternating braids. A natural approach is to relate the collapsed triangulations for different segments by Pachner moves that preserve the index.

Another open problem is to derive the collapse, which we impose by hand, from a cyclic trace on the crossing kernel. This would give a Markov trace, and hence a knot invariant, directly from the octahedral $R$-matrix.

It also remains to extend the closure to knots without an alternating braid representative, such as $5_2$ and $6_1$, which need other cases of the collapse.

For the lattice model, it would be interesting to study the checkerboard IRF model introduced above, in particular its inversion relations and its free energy, as was done for the $SU(2)$ model in \cite{Gahramanov:2015cva}. We expect similar constructions for other gauge/YBE solutions, for example for the pentagon identities for the lens space $L(r,-1)$ \cite{Cetin:2026ctu} and the corresponding star-triangle master solution \cite{Cetin:2026cix}.

The ingredients used here also have $p$-adic counterparts: a unitary factorized Yang-Baxter operator \cite{Gahramanov:2026qnx}, a $p$-adic pentagon identity with a Bailey lemma and state integrals on ideal triangulations \cite{Gahramanov:2026deq}, and supersymmetric gauge theories \cite{Gahramanov:2026olc}. Quantum dilogarithms over general local fields were constructed by Garoufalidis and Kashaev \cite{Garoufalidis:2023dhd}. It would be interesting to find a $p$-adic analogue of the octahedral crossing kernel and of its braid closures.

Finally, it would be interesting to relate our braid closures to the meromorphic 3D index of Garoufalidis and Kashaev \cite{Garoufalidis:2017xah} and to the Teichm\"uller TQFT of Andersen and Kashaev \cite{EllegaardAndersen:2011vps}.

\begin{acknowledgments}
We would like to thank the members of the Istanbul Integrability and Stringy Topics Initiative (\href{https://istringy.org}{istringy.org}) for discussions. Y.~Y\i ld\i r\i m is partially supported by the T\"UB\.ITAK 2209-A program. Parts of the computations, of the code and of the drafting of this paper were carried out with the assistance of Claude (\mbox{Anthropic}) and ChatGPT (\mbox{OpenAI}). Anthropic provided access to its Claude models through the Claude Team plan for scientists program, and \mbox{OpenAI} provided access to ChatGPT through the ChatGPT for Academic Researchers program.
\end{acknowledgments}

\ifrevtex
 \bibliography{refs}
\else
 \bibliographystyle{unsrt}
 \bibliography{refs}
\fi

\end{document}